\documentclass{article}
\usepackage[T1]{fontenc}
\usepackage[utf8]{inputenc}
\usepackage{ismir} 
\usepackage{amsmath,cite,url}
\usepackage{graphicx}
\usepackage{color}
\usepackage[bookmarks=false,hidelinks]{hyperref}
\usepackage{booktabs}
\usepackage{pifont}

\usepackage{tikz}
\usetikzlibrary{arrows.meta, positioning, shapes.geometric, fit, backgrounds}
\usepackage[table]{xcolor} 
\usepackage{colortbl}
\usepackage{multirow}
\usepackage{tikz}
\usepackage{makecell}
\usepackage{subcaption}

\usepackage{xcolor}

\newcommand{\blue}[1]{#1}

\usetikzlibrary{arrows.meta, positioning, fit, backgrounds, calc}
\definecolor{crnnfill}{RGB}{240,240,255}
\definecolor{convfill}{RGB}{225,225,250}
\definecolor{outfill}{RGB}{235,250,235}
\definecolor{refinefill}{RGB}{255,245,230}
\definecolor{bestrow}{RGB}{220,237,255}
\definecolor{audiorow}{RGB}{255,235,220}
\title{STRAdi: Real-Time Violin Transcription \\for Score Following}

\multauthor
  {Sein Lee \hspace{1cm} Jiyun Park \hspace{1cm} Juhan Nam}
  {Graduate School of Culture Technology, KAIST, South Korea\\
  {\tt\small \{seinlee, june, juhan.nam\}@kaist.ac.kr}
  }

\def\authorname{S. Lee, J. Park and J. Nam}

\begin{document}

\maketitle
\begin{abstract}
Automatic music transcription and score following have been extensively studied for piano, but violin remains underexplored. Weak onsets, continuous pitch variation from vibrato and portamento, limited training data, and frequent silences in ensemble settings make both tasks particularly challenging. Moreover, existing violin transcription models have mainly focused on offline processing, which limits their use in real-time applications. \blue{To address this gap, we propose STRAdi, a fully causal violin transcription model designed for streaming inference, and pair it with a symbolic tracker for real-time score following.} Despite strict causality, \blue{STRAdi} remains competitive with its offline non-causal counterpart. \blue{The resulting transcribe-and-track pipeline} improves tracking robustness over audio-based baselines. In particular, the pipeline is more robust to violin-silent passages than audio-based trackers.
\end{abstract}

\section{Introduction}\label{sec:introduction}

Real-time systems that respond to live music performance
have seen a growing adoption in recent years, with applications
ranging from interactive practice and score-aware music
education to automatic accompaniment~\cite{makemusic_smartmusic,
metronaut, mypianist}.
These systems depend on two components:
automatic music transcription (AMT) to perceive what is being
played, and score following to align that performance to the score.
For piano, both have advanced rapidly~\cite{hawthorne2018onsets,
hawthorne2021sequence,Kong:21,toyama2023hft,park_matchmaker_2025},
with recent progress extending to efficient and real-time
transcription as well~\cite{kwon2024towards,kusaka2024mobileamt,
hu2025minimum}; but equivalent progress has not followed for
accompanied solo instruments such as violin, flute, and cello.
Despite its central role in solo, chamber, and orchestral repertoire, violin is acoustically among the most demanding instruments for both AMT and score following.

\begin{figure}[t]
  \centering
  \includegraphics[width=0.8\columnwidth]{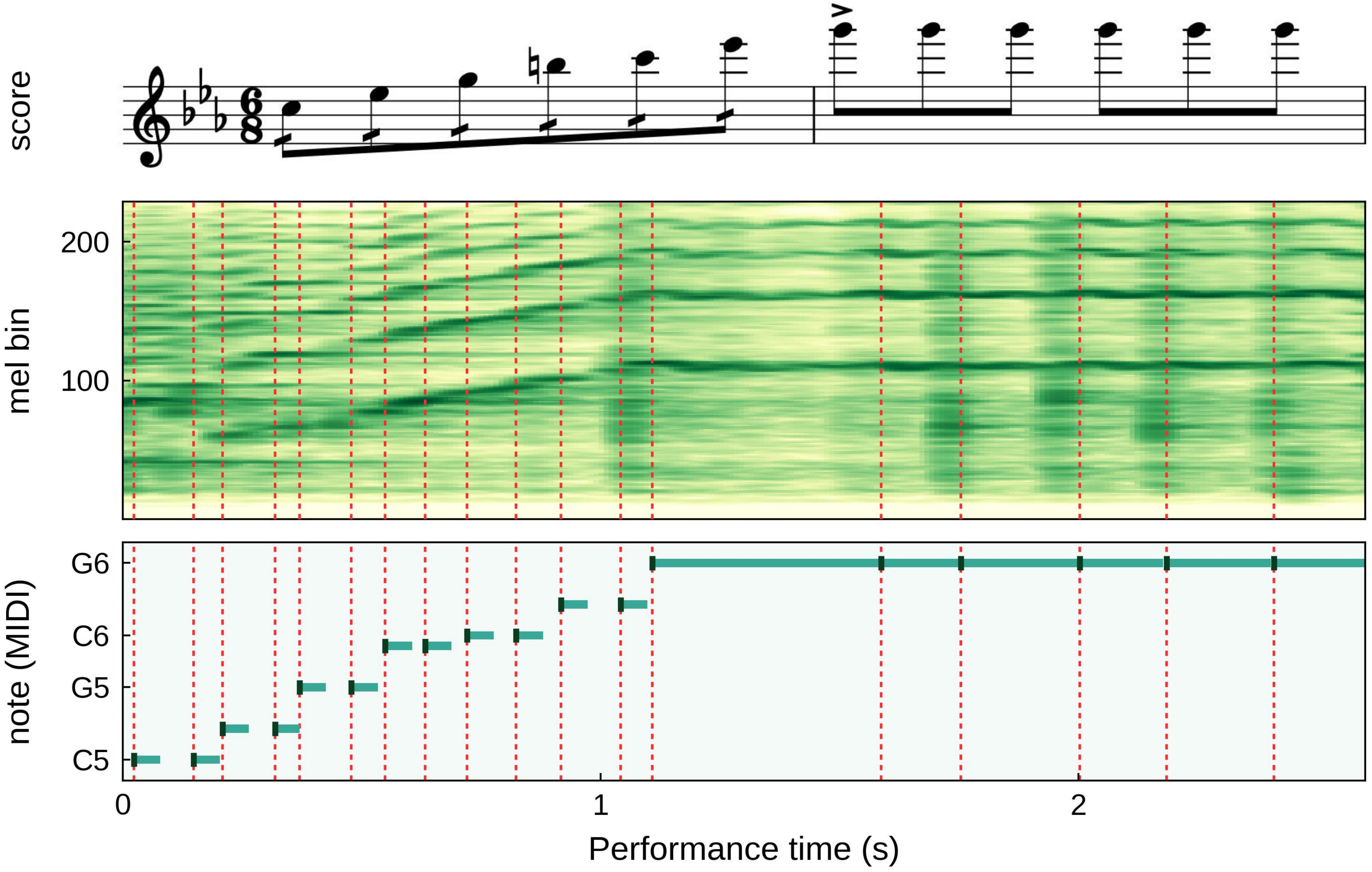}
  \vspace{-7pt}
  \caption{Violin example: score (top), mel-spectrogram (middle), and ground-truth note annotations (bottom).}
  \label{fig:violin-audio}
  \vspace{-20pt}
\end{figure}

Violin poses two major challenges for AMT: acoustic complexity and data scarcity.
Its onsets are weak and non-percussive, and its spectral envelope varies substantially with playing technique, causing piano-trained models to miss notes and produce octave errors.
Continuous pitch variation from vibrato and portamento further blurs note boundaries, leaving onsets and offsets ambiguous even to expert listeners. 
Figure~\ref{fig:violin-audio} illustrates how violin attacks blend into the mel-spectrogram, making onset detection difficult.
Annotated violin corpora also remain far smaller than piano ones, limiting the scale of supervision available.
The few existing violin transcription models~\cite{Tamer2023, wang2026vioptt} address these issues with violin-specific designs yet operate offline, and no real-time violin transcriber currently exists.

Score following faces its own set of challenges on violin.
Unlike piano, violin produces soft gradual onsets and
continuous pitch variation through vibrato and portamento,
properties that degrade the chroma or spectral features
on which audio-based score following trackers rely~\cite{Dixon:05, arzt_towards_2010,nakamura2016real}.
In solo settings such as individual part practice or ensemble
performance with a dedicated microphone, extended rests
introduce a further failure mode, as silent frames provide
no pitch anchor. For piano, these failures have been sidestepped by
transcribe-and-track pipelines~\cite{peter2025pairing}, in
which a real-time transcriber~\cite{kwon2024towards} converts
audio into note events that a symbolic tracker consumes.
The same approach would benefit violin even more, but no
real-time violin transcriber has been available to build
this pipeline.

We close this gap with two contributions.
\textit{First}, we propose \blue{STRAdi (Streaming Transcription for Real-time Alignment),} a fully causal violin transcription
model\footnote{\url{https://github.com/seingreen/STRAdi}} that achieves competitive accuracy under strict
streaming constraints.
\textit{Second}, we \blue{use STRAdi as the transcription frontend to
extend transcribe-and-track to violin,} feeding its note events into
symbolic trackers to reframe alignment as symbolic rather than audio-based
matching. 
Experiments with multiple symbolic trackers on violin repertoire
show that this approach consistently improves tracking robustness
and alignment rates over audio-based input, particularly during
violin-silent passages.

\section{Related Work}\label{sec:related}

Neural music transcription has been shaped largely by piano.
Early framewise neural classifiers~\cite{sigtia2016end,kelz2016potential} gave way to the onset-and-frame~\cite{hawthorne2018onsets}; 
later CRNN-based models improved temporal precision through onset and offset regression~\cite{Kong:21}, and transformer variants replaced frame-grid predictions with note-event sequences~\cite{hawthorne2021sequence,mt3}. 
More recent work explores refinement-based approaches such as diffusion models~\cite{kim2025d3rm}, lightweight instrument-agnostic models~\cite{basicpitch}, and reduces the reliance on aligned annotations~\cite{cheuk2021reconvat,maman2022unaligned}. 
Piano research has also begun to address online and real-time AMT, including efficient neural autoregressive models for real-time piano transcription~\cite{kwon2024towards}, lightweight online systems designed for diverse recording conditions and mobile-device deployment~\cite{kusaka2024mobileamt}, and minimum-latency adaptations that eliminate non-causal processing and analyze latency-accuracy trade-offs in real-time piano transcription~\cite{hu2025minimum}. 
Compared with piano, violin transcription remains much less explored.
\blue{MUSC~\cite{Tamer2023} is a high-resolution violin transcription model} trained with piece-level weak labels, while VioPTT~\cite{wang2026vioptt} incorporates technique-aware training and synthetic data augmentation. Both focus on offline transcription, and recent online and real-time advances have not yet been evaluated on violin, whose weak onsets and continuous pitch pose additional challenges for causal modeling.

Score following was introduced in the mid-1980s ~\cite{Dannenberg:84,vercoe1984synthetic}, initially targeting wind instruments and keyboards and operating on note-level event streams or detected pitch events instead of raw audio.
As systems moved toward direct audio representations such as chroma and spectral features, two algorithmic families emerged: probabilistic state-space models~\cite{cano1999score,raphael2001music,nakamura2015autoregressive,nakamura2015outer} and online dynamic time warping~\cite{Dixon:05,arzt_towards_2010}, later extended to orchestral music but still centered on piano benchmarks~\cite{Arzt:15}.
Work on monophonic instruments~\cite{nakamura2016real} and singing voice~\cite{brazier2021line,park2024real} addressed specific non-piano settings, but continuous-pitch bowed strings such as violin remain without a dedicated real-time solution.
Score following with symbolic input has also been developed for automatic accompaniment~\cite{cancinochacon2023accompanion}.
Symbolic note alignment extends this to note-level matching between performance MIDI and score notes, with recent work addressing online alignment~\cite{peter2023online} and learned representations for robust offline alignment~\cite{peter2024gluenote}.
The Matchmaker framework~\cite{park_matchmaker_2025} provides a unified benchmark for score following, though evaluation remains limited to piano audio.
Pairing a causal transcriber with a symbolic tracker has been shown to approach the oracle MIDI upper bound for piano~\cite{peter2025pairing}.
Our work provides the missing causal violin transcription model and extends the transcribe-and-track paradigm beyond piano.

\section{Method}\label{sec:method}

\begin{figure}[t]
  \centering
  \includegraphics[width=1\columnwidth]{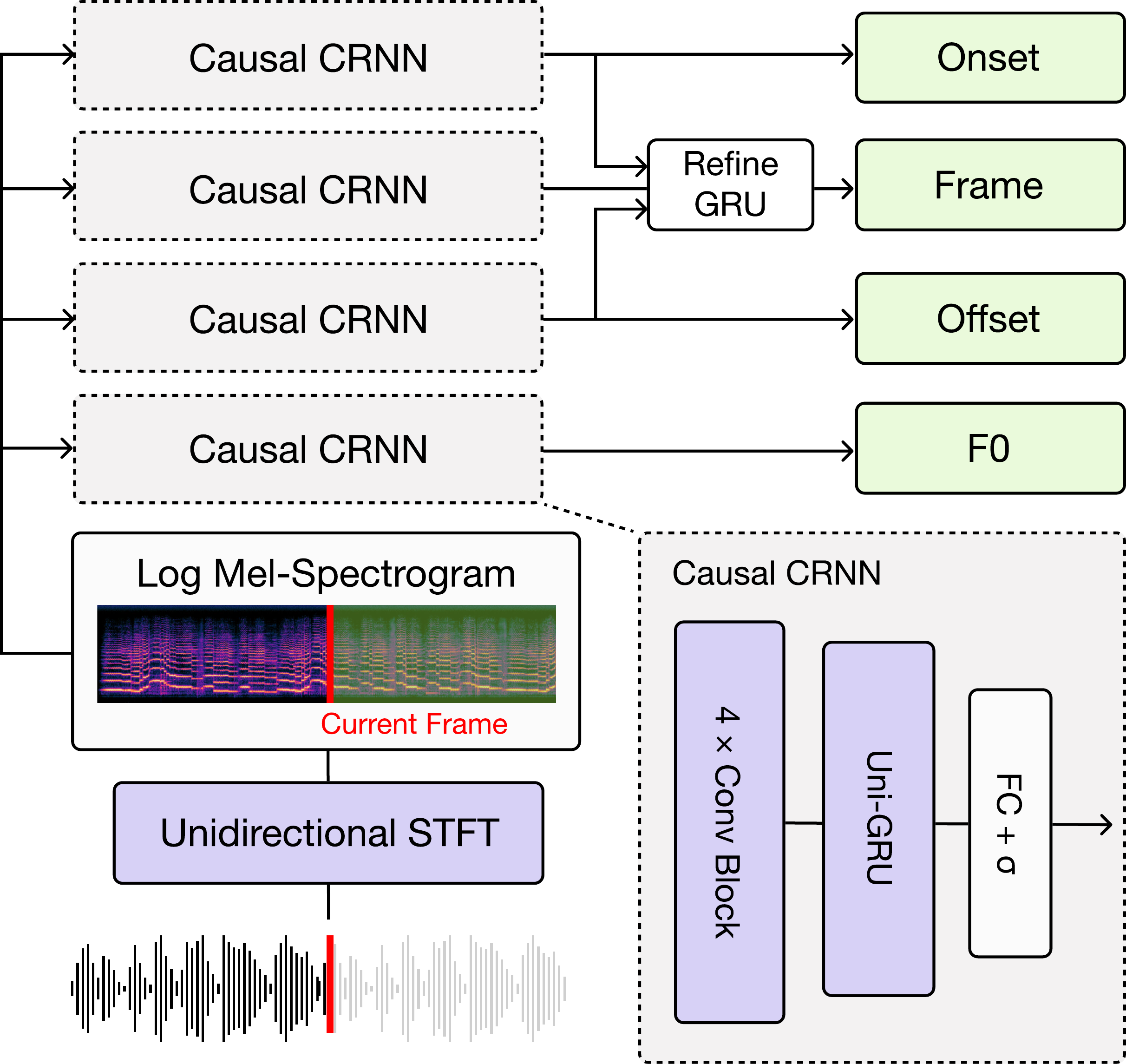}
  \caption{STRAdi architecture. Purple: components
modified for causality; green: output heads.}
  \label{fig:model}
  \vspace{-15pt}
\end{figure}

\subsection{Causal Violin Transcription Model}\label{sec:transcription}

\blue{We build STRAdi by adapting the CRNN architecture of
Kong et al.~\cite{Kong:21} for fully causal violin transcription
with three modifications.}
First, we use a causal, left-aligned STFT so that each
spectrogram frame depends only on past and current audio samples. 
Second, we replace all convolutional
layers with causal convolutions using asymmetric temporal
padding. Third, we replace the bidirectional GRU with a
unidirectional GRU of equivalent capacity (512 hidden
units). For stable streaming inference, we additionally replace
batch-dependent normalization in the convolutional blocks
with GroupNorm\blue{~\cite{group-normalization}} and use a stateful streaming wrapper that
preserves a one-window audio buffer and the hidden states
of all GRUs across chunks.

\blue{We also replace the original velocity prediction branch with
an F0 salience branch, following MUSC~\cite{Tamer2023}.} Unlike piano, violin datasets
typically lack meaningful velocity annotations, whereas F0
estimation is important for capturing the continuous pitch
variation characteristic of violin performance. Following MUSC~\cite{Tamer2023}, we use 58 pitch classes covering
the violin range and 580 F0 bins at 10-cent resolution.
\blue{For an input log-mel spectrogram with $T$ frames, the
onset, offset, and frame outputs have shape $T \times 58$, while
the F0 salience output has shape $T \times 580$.}

Each head consists of an independent CRNN that receives the
log-mel spectrogram and produces its own prediction.
The CRNN contains four convolutional blocks (48, 64, 96, 128
channels) with frequency-only pooling, followed by a fully
connected layer with LayerNorm and a two-layer GRU, with a
final fully connected layer and sigmoid activation.
The frame output is refined by a separate GRU that receives
the concatenation of frame, onset (detached), and offset
(detached) predictions.

\blue{At inference time, the model maintains an internal audio buffer
of one STFT window ($2048$ samples, $128$\,ms), which is prepended
to each new chunk before the STFT so that frames spanning a chunk
boundary remain continuous.} Combined with the causal STFT
and the persistent GRU hidden state, \blue{this yields a model-intrinsic delay of $128$\,ms from the causal STFT window, excluding input chunking.}

\subsection{Score Following}\label{sec:score_following}

Our score-following pipeline follows the transcribe-and-track paradigm~\cite{peter2025pairing}, pairing the causal violin transcription model (Section~\ref{sec:transcription}) with a symbolic score tracker.
Rather than matching raw audio features against the score, the transcription frontend converts the audio stream into discrete note events that are directly comparable to the symbolic score representation, decoupling alignment accuracy from the acoustic variability of the instrument.
Hereafter, we refer to the score following module as the \textit{tracker}.

We compare three input conditions.
\textbf{GT-MIDI} feeds ground-truth performance directly to the tracker, bypassing transcription entirely to isolate the tracker's intrinsic performance from transcription errors and \blue{provide an oracle-input reference.}
\textbf{Audio} is the conventional baseline, where trackers operate directly on frame-level audio features extracted from the performance. 
For this condition, we render the reference score with a violin soundfont (All-Around Violin, \texttt{aaviolin.sf2} \footnote{\url{https://www.polyphone.io/en/soundfonts/bowed-strings/270-all-around-violin}}).
\textbf{STRAdi} is our transcription-based condition, where the model's note-level outputs are passed to the tracker in real time.

We evaluate two representative trackers from complementary families.
OLTWArzt~\cite{arzt_towards_2010,Arzt:15} is an OLTW-based tracker originally designed for audio input using chroma features, here extended to accept symbolic MIDI input for use in the \blue{STRAdi} and GT-MIDI conditions;
for the audio condition, we use chroma features as in the original work.
OuterProductHMM (OPHMM) is an HMM-based tracker that models score position as a hidden state; 
we use its MIDI variant~\cite{nakamura2015outer} for symbolic input conditions and its audio variant~\cite{nakamura2016real} for the audio condition, using CQT and spectral flux features as in the original work.
Both are implemented \blue{with default parameters} in the \textit{Matchmaker} framework\footnote{\url{https://github.com/pymatchmaker/matchmaker}}.

\section{Experimental Setup}\label{sec:experiments}

\subsection{Datasets}\label{sec:datasets}

For transcription, the model is trained on \blue{the solo-violin data
released with the MUSC model}~\cite{Tamer2023} and on
MOSA~\cite{Huang:24}. \blue{The MUSC data contain} solo violin
etudes with aligned MIDI annotations \blue{(834 accessible audio
files, 29.2\,hours)}, while MOSA provides professionally recorded
multi-instrument performances, from which we use only the violin
\blue{tracks (465 audio files, 19.1\,hours)}.

Evaluation is conducted on three test sets\blue{,} URMP~\cite{li2018creating},
Bach10~\cite{duan2010multiple}, and \blue{KRAISLER~\cite{kraisler}}.
URMP consists of multi-track chamber recordings
with per-instrument audio, note annotations, and F0 trajectories;
we use 34 violin tracks. Bach10 contains 10 Bach chorales rendered
from aligned MIDI with sampled instruments; we use the violin tracks.
\blue{KRAISLER is a multi-track piano--violin duet dataset with
note-level onset annotations and MusicXML scores. For each of its
20 pieces, we use the violin track in raw, studio, and hall versions,
yielding 60 audio files for transcription evaluation.} For score following, we evaluate on URMP and KRAISLER only.

The three test sets differ in transcription difficulty. URMP is the
easiest, as its playing style closely matches the training data.
Bach10 is rendered from aligned MIDI with sampled solo violin tracks,
resulting in artificially sharp onsets and relatively uniform timbre,
and is a small set of 10 tracks. KRAISLER is the most challenging,
containing expressive violin performances with heavy vibrato, fast passages, \blue{portamento, and varied mixing conditions.}

\subsection{Training Details}\label{sec:training}

We use the AdamW optimizer with $\beta_{1} = 0.9$,
$\beta_{2} = 0.999$, and weight decay $10^{-4}$, an initial learning rate of $10^{-4}$ and a cosine
annealing scheduler with $\eta_{\min} = 10^{-7}$.
The input is a
log-mel spectrogram computed from $16$\,kHz audio with hop
size $160$ samples, window size $2048$ samples, and $229$
mel bins. At each iteration, we sample a batch of $2$ segments of $10$\,seconds from random starting points in the training set, and apply independent pitch-shift augmentations of up to 5 semitones before mel-spectrogram conversion.
Training runs for up to 100 epochs.
Targets for onset, offset, and frame are derived from
note-level annotations. \blue{F0 targets are estimated with CREPE~\cite{crepe} for all
audio files used for training and validation (834 MUSC and 465 MOSA).} The training loss sums binary
cross-entropy terms over onset, offset, and frame heads with positive weights of 10, 5, and 3 to counter class imbalance, plus a binary cross-entropy term for the F0 salience head.
At inference, onset, frame, and offset thresholds
are all set to $0.5$ for note extraction. \blue{Notes are extracted independently for each pitch, starting at an
onset and ending when frame activity falls below the threshold or an
offset is detected, allowing simultaneous notes.}
We also construct an offline variant of the model by
reverting the three causal modifications, centered STFT, symmetric
convolutions, and bidirectional
GRU, which serves as an offline reference in our transcription
experiments.
 
\subsection{Evaluation Metrics}\label{sec:metrics}

\begin{table*}[t]
\centering
\resizebox{\textwidth}{!}{%
\begin{tabular}{@{}lcc cccc cccc cccc cc@{}}
\toprule
& & & \multicolumn{4}{c}{\textbf{URMP}} & \multicolumn{4}{c}{\textbf{Bach10}} & \multicolumn{4}{c}{\textbf{KRAISLER}} & \multicolumn{2}{c}{\textbf{Overall}} \\
\cmidrule(lr){4-7} \cmidrule(lr){8-11} \cmidrule(lr){12-15} \cmidrule(lr){16-17}
\textbf{Model} & \textbf{Mode} & \blue{\textbf{Train Set}} & P & R & F1 & F1$_{\text{no}}$ & P & R & F1 & F1$_{\text{no}}$ & P & R & F1 & F1$_{\text{no}}$ & F1 & F1$_{\text{no}}$ \\
\midrule
MUSC$^\dagger$ \cite{Tamer2023}
  & Offline & MUSC
  & \textbf{86.5} & \underline{83.1} & \textbf{84.6} & 93.0
  & 65.0 & 64.8 & 64.8 & 77.0
  & 39.4 & 43.7 & 40.9 & 60.5
  & 57.5 & 72.7 \\

VioPTT$^\dagger$ \cite{wang2026vioptt}
  & Offline & MOSA
  & \underline{86.1} & \textbf{83.6} & \underline{84.5} & 93.1
  & 68.1 & 71.8 & 69.9 & 79.5
  & \textbf{60.5} & 53.8 & 56.7 & 75.6
  & 67.1 & 81.7 \\

\textbf{STRAdi (Ours)}
  & \textbf{Offline} & MUSC+MOSA
  & 84.1 & 80.8 & 82.4 & \underline{94.4}
  & \textbf{77.7} & \underline{79.6} & \textbf{78.5} & \textbf{88.0}
  & \underline{57.3} & \textbf{61.2} & \textbf{59.0} & \textbf{78.0}
  & \textbf{68.5} & \textbf{84.3} \\
\midrule
STRAdi (Ours)
  & Online & MUSC
  & 81.9 & 80.9 & 81.3 & 93.3
  & 67.2 & 78.0 & 72.1 & 82.5
  & 50.0 & 59.5 & 54.0 & 74.0
  & 64.7 & 81.1 \\

STRAdi (Ours)
  & Online & MOSA
  & 82.9 & 76.9 & 79.7 & 91.9
  & 74.4 & 75.4 & 74.9 & 85.3
  & 33.4 & 46.9 & 38.4 & 61.7
  & 55.4 & 73.8 \\

\textbf{STRAdi (Ours)}
  & \textbf{Online} & MUSC+MOSA
  & 83.2 & 82.5 & 82.8 & \textbf{94.6}
  & \underline{75.2} & \textbf{79.9} & \underline{77.4} & \underline{85.8}
  & 53.8 & \underline{60.4} & \underline{56.8} & \underline{76.3}
  & \underline{67.3} & \underline{83.2} \\
\bottomrule
\end{tabular}%
}
\vspace{-5pt}
\caption{Note-level transcription results (\%). Onset tolerance: 50\,ms; offset ratio: 20\%.
  $^\dagger$URMP and Bach10 values are taken from the original papers; KRAISLER
  results are from our unified evaluation as neither baseline reports them.}
\label{tab:main}
\vspace{-10pt}
\end{table*}

For transcription, we report note-level Precision (P),
Recall (R), F1, and F1$_{\text{no}}$ using the
\texttt{mir\_eval} framework~\cite{raffel2014mir_eval}.
For P, R, and F1, a note is considered correct if its
pitch is within 50\,cents, the onset is within 50\,ms,
and the offset is within 20\% of the note duration or
50\,ms, whichever is larger.
F1$_{\text{no}}$ applies the same criteria without
considering offsets.

\blue{
For score following, we build on prior evaluation work~\cite{cont2007mirex} and assess robustness and precision separately, prioritizing robustness.
In a real-time setting, an unrecovered loss of position constitutes a system-level failure whose subsequent errors cannot be corrected post hoc and may dominate aggregate precision metrics.
We therefore first assess robustness using tracking rate (TR), defined as the fraction of evaluated performances that remain successfully tracked.
For successfully tracked performances, we then assess precision using alignment errors measured at annotated note onsets.
Similar to the beat-based evaluation in~\cite{duan2011state}, we measure the absolute difference between the estimated and reference score positions in beats at each note event.
Starting at the first annotated violin note onset, we divide each performance into non-overlapping 10-second windows and compute the median absolute beat error within each nonempty window; windows without annotated onsets are excluded.
A performance is classified as lost if this median exceeds 2.0 beats in at least two windows, so one failed window is tolerated.
For successfully tracked performances, we report the mean and standard deviation of absolute note-onset errors (MeanAE and SD) and the alignment rates within 0.5, 1.0, and 2.0 beats.
}

For the transcribe-and-track pipeline, we report real-time factor (RTF), defined as processing time divided by performance duration, measured separately for \blue{STRAdi alone} and the full
\blue{STRAdi+tracker pipeline}.

\vspace{-6pt}
\section{Results and Discussion}\label{sec:results}
 
\subsection{Causal Violin Transcription Results}\label{sec:transcription_results}

Table~\ref{tab:main} compares our causal online model against
our non-causal offline variant and two prior offline
baselines, MUSC~\cite{Tamer2023} and VioPTT~\cite{wang2026vioptt},
under a unified evaluation protocol. As described in
Section~\ref{sec:datasets}, the three test sets differ
substantially in expected difficulty, and the performance trend
follows the same order. The Overall column is a file-weighted
average over all \blue{$104$} test files.

Our best online model, trained on MUSC+MOSA, reaches \blue{$67.3\%$}
overall F1 and \blue{$83.2\%$} F1$_{\text{no}}$, within $1.2$ and
$1.1$ points of our own non-causal offline variant at \blue{$68.5\%$}
and \blue{$84.3\%$}. Strict causality therefore costs very little in
accuracy. The online model also matches the strongest prior offline baseline,
VioPTT, in overall F1 \blue{at $67.3\%$ versus $67.1\%$}, and
outperforms MUSC \blue{at $57.5\%$}. At the dataset level, it surpasses
both prior baselines on Bach10, scoring $77.4$ against
$64.8$ for MUSC and $69.9$ for VioPTT, and attains the highest
URMP F1$_{\text{no}}$ at $94.6$. Notably, the online model remains close to the
offline counterpart across all three test sets, indicating
that most note-level structure can be recovered without
future context. The largest gap appears on KRAISLER, our most
expressive and acoustically challenging set, suggesting
that strict causality mainly affects passages with heavier
vibrato, portamento, and rapid articulation changes.
Overall, these results support the feasibility of real-time
violin transcription under strict streaming constraints.

\begin{table}[t]
\centering
\setlength{\tabcolsep}{4pt}
\resizebox{0.9\columnwidth}{!}{%
\begin{tabular}{@{}l cccc@{}}
\toprule
& \multicolumn{4}{c}{\textbf{F1}} \\
\cmidrule(lr){2-5}
\textbf{Model} & \textbf{URMP} & \textbf{Bach10} & \textbf{KRAISLER} & \textbf{Overall} \\
\midrule
Offline
  & 82.4 & \textbf{78.5} & \textbf{59.0} & \textbf{68.5} \\
\midrule
Online (baseline)
  & 82.8 & 77.4 & 56.8 & 67.3 \\
\quad w/ center STFT
  & 78.9 & 69.2 & 51.9 & 62.4 \\
\quad w/ \blue{symmetric} conv
  & 81.4 & \underline{77.5} & \underline{58.3} & 67.7 \\
\quad w/ BiGRU
  & \textbf{84.1} & 75.7 & 57.6 & \underline{68.0} \\
\quad w/o F0 head
  & \underline{83.3} & 74.3 & 56.0 & 66.7 \\
\bottomrule
\end{tabular}}
\vspace{-5pt}
\caption{Design ablations (\%, MUSC+MOSA).}
\label{tab:ablation}
\vspace{-15pt}
\end{table}

\subsubsection{Training data composition}
Beyond the architectural comparison, Table~\ref{tab:main}
also shows that training data composition matters. Using only MUSC reaches \blue{$64.7\%$} overall, and only MOSA
reaches \blue{$55.4\%$}, whereas combining both yields
\blue{$67.3\%$}. The two
corpora contribute complementary coverage of violin timbres
and recording conditions, so combining them is necessary to
reach the full-data performance.

\begin{table*}[t]
  \centering
  \footnotesize
  \renewcommand{\arraystretch}{1.1}
  \setlength{\tabcolsep}{4.2pt}
  \begin{tabular}{l l c c c c c c}
  \toprule
  \multirow{3}{*}{\textbf{Dataset}} &
  \multirow{3}{*}{\textbf{Input + Method}} &
  \multicolumn{1}{c}{\textbf{Robustness}} &
  \multicolumn{5}{c}{\textbf{Precision}} \\[-2pt]
  \cmidrule(lr){3-3}
  \cmidrule(lr){4-8}
  & &
  \multirow{2}{*}{
    \makecell{\textbf{Tracking Rate (\%)} $\uparrow$\\[-1pt]\textbf{($n/N$)}}
  } &
  \multicolumn{2}{c}{\textbf{Error (beat) $\downarrow$}} &
  \multicolumn{3}{c}{\textbf{Align Rate (\%) $\uparrow$}} \\[-2pt]
  \cmidrule(lr){4-5}
  \cmidrule(lr){6-8}
  & & &
  \textbf{MeanAE} &
  \textbf{SD} &
  $\leq$0.5b &
  $\leq$1.0b &
  $\leq$2.0b \\[-1pt]
  \midrule
  URMP & GT-MIDI + OLTWArzt
       & 85.3\,(29/34) & 0.461 & 1.091 & 79.5 & 89.7 & 96.4 \\
       & GT-MIDI + OPHMM
       & 94.1\,(32/34) & 0.298 & 0.825 & 86.1 & 94.8 & 98.3 \\[-1pt]
  \cmidrule(lr){2-8}
       & Audio + OLTWArzt
       & 23.5\,(8/34) & 0.595 & \textbf{0.966} & 73.2 & 82.0 & 93.0 \\
       & Audio + OPHMM
       & 67.6\,(23/34) & 0.746 & 2.109 & 72.1 & 84.7 & 91.9 \\
       & STRAdi + OLTWArzt (Ours)
       & \textbf{85.3\,(29/34)} & \textbf{0.331} & 1.092
       & \textbf{85.8} & \textbf{91.5} & \textbf{96.5} \\
       & STRAdi + OPHMM (Ours)
       & \underline{73.5\,(25/34)} & 1.880 & 12.852
       & 83.1 & 88.9 & 93.2 \\[-1pt]
  \midrule
  KRAISLER & GT-MIDI + OLTWArzt
       & 100.0\,(20/20) & 0.374 & 0.861 & 84.7 & 91.6 & 97.3 \\
       & GT-MIDI + OPHMM
       & 95.0\,(19/20) & 0.593 & 3.631 & 82.6 & 89.9 & 96.6 \\[-1pt]
  \cmidrule(lr){2-8}
       & Audio + OLTWArzt
       & 43.3\,(26/60) & 0.949 & 1.820 & 62.4 & 77.3 & 88.2 \\
       & Audio + OPHMM
       & 60.0\,(36/60) & 1.001 & 2.088 & 66.2 & 79.0 & 90.4 \\
       & STRAdi + OLTWArzt (Ours)
       & \textbf{95.0\,(57/60)} & \textbf{0.612} & \textbf{0.958}
       & \textbf{75.7} & \textbf{87.1} & \textbf{95.6} \\
       & STRAdi + OPHMM (Ours)
       & \underline{83.3\,(50/60)} & 2.512 & 14.370
       & 71.1 & 82.8 & 91.7 \\
  \bottomrule
  \end{tabular}
  \caption{Violin score-following results \blue{on complete recordings}
  (URMP, $34$ tracks; KRAISLER, $60$ recordings from $20$ pieces;
  precision metrics pool annotated note onsets across successfully tracked performances).
  \blue{For KRAISLER, GT-MIDI is evaluated once per piece, whereas Audio and STRAdi are evaluated on all three mix versions.
  GT-MIDI: oracle performance input;}
  Audio: audio baseline;
  \blue{STRAdi: proposed transcription frontend.}}
  \label{tab:sf_results}
  \vspace{-10pt}
\end{table*}

\subsubsection{Cost of causality}

We next quantify how much each causal modification costs.
Table~\ref{tab:ablation} isolates the effect of each non-causal
operation by relaxing exactly one at a time from the otherwise
causal model. The centered STFT \blue{remains the most harmful
change, dropping overall F1 from $67.3\%$ to $62.4\%$ across
all three evaluation sets. At a fixed window size, centering
exchanges past context for future samples rather than adding
information, suggesting that past context is more useful in
our setting.}

\blue{Symmetric convolutions yield a small gain to $67.7\%$,
mainly through KRAISLER, while BiGRU reaches $68.0\%$, within
$0.5$ points of the offline model. This suggests that
longer-range future context from recurrence accounts for most
of the offline advantage, although the effect of non-causal
context varies across datasets.}

\subsubsection{Contribution of F0 prediction}

The bottom row of Table~\ref{tab:ablation} removes the F0
salience head from the fully causal model. Overall F1 drops
by \blue{$0.6$} points to \blue{$66.7\%$}, with \blue{drops of
$3.1$ points on Bach10 and $0.8$ points on KRAISLER}, while URMP
is essentially unchanged at \blue{$+0.5$}. The F0 head thus acts
as an auxiliary task \blue{whose benefit is clearest on the harder
evaluation sets}, where pitch-aware features sharpen the note-level
predictions.

\subsection{Score Following Results}\label{sec:sf_results}

\begin{figure}[t]
  \centering
  \includegraphics[width=\columnwidth]{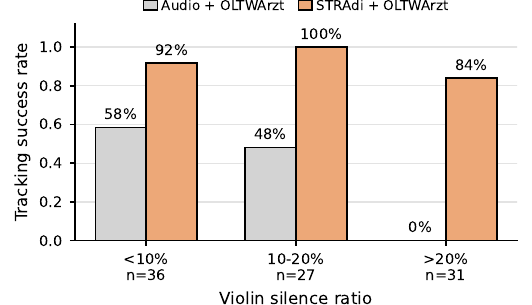}
  \vspace{-10pt}
  \caption{Effect of violin silence on OLTWArzt tracking success with Audio or STRAdi input (URMP + KRAISLER, $n{=}94$).}
  \label{fig:silence}
  \vspace{-10pt}
\end{figure}

Table~\ref{tab:sf_results} reports score following results on URMP and KRAISLER with GT-MIDI, Audio, and STRAdi input.
With OLTWArzt, STRAdi raises TR from 23.5\% to 85.3\% on URMP and from 43.3\% to 95.0\% on KRAISLER, with lower MeanAE and higher alignment rates.
On URMP, it also matches GT-MIDI in TR while achieving lower MeanAE.
With OPHMM, STRAdi likewise improves TR and alignment rates over Audio; its higher MeanAE and SD indicate severe outliers but may partly reflect the larger, more challenging set of tracked performances.
Overall, STRAdi consistently improves robustness across trackers while largely preserving alignment precision.

\begin{figure}[t]
  \centering
  \includegraphics[width=\columnwidth]{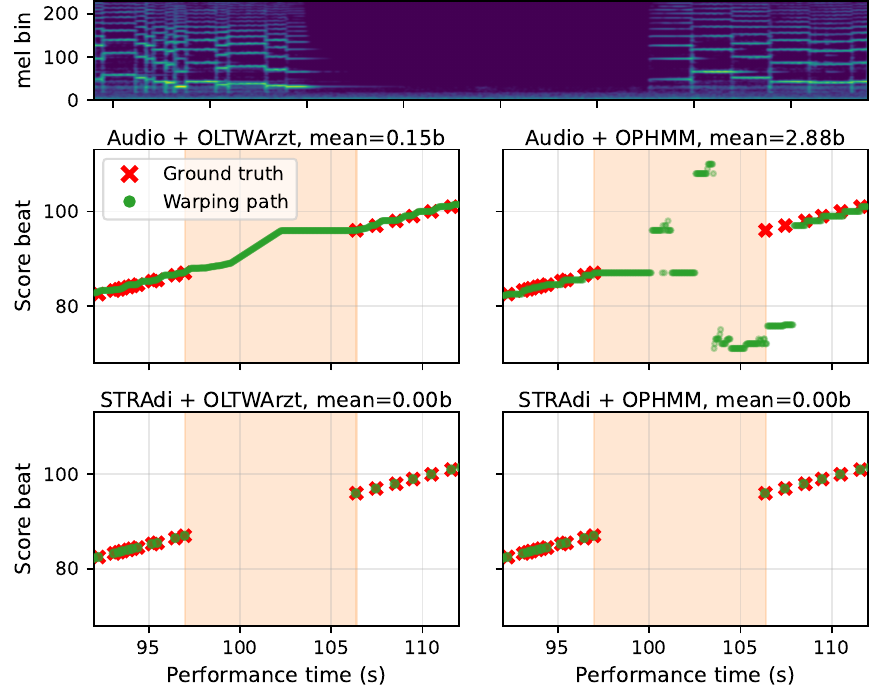}
  \caption{Score-following across a 9.4\,s rest in \textit{The Art of Fugue}
  (Bach, BWV~1080, violin~1; URMP dataset).}
  \label{fig:fugue}
  \vspace{-10pt}
\end{figure}

\subsubsection{Rest handling in solo-in-ensemble tracking}

\blue{
Rest passages remove the pitch cues required by audio-based trackers and therefore pose a major challenge in violin-part tracking.
Even in the isolated violin streams evaluated here, residual or non-pitched energy can trigger spurious updates during rests.
This failure mode is less prominent in piano-focused benchmarks, which typically contain fewer extended target-instrument silences.
Both trackers can hold their score position through vertical DTW steps or HMM self-transitions, but residual observations may still cause incorrect advances.
The STRAdi frontend mitigates this failure mode: it emits no event, allowing the tracker to hold position.
}

\blue{Figure~\ref{fig:silence} is consistent with this interpretation: Audio+OLTWArzt declines sharply as the silence ratio increases, whereas STRAdi+OLTWArzt maintains a higher tracking success rate in every silence-ratio group.}
\blue{Figure~\ref{fig:fugue} provides a concrete example: during a 9.4\,s rest in \textit{The Art of Fugue} (URMP), the two audio-input trackers drift to incorrect positions, whereas both STRAdi-input trackers hold their positions and re-enter with zero error.}

\subsubsection{Tracker robustness to AMT noise}

\blue{Within the audio condition, OPHMM achieves a higher TR than OLTWArzt on URMP (67.6\% vs.\ 23.5\%).
This gap is larger on URMP than on KRAISLER, consistent with the greater prevalence of extended rests in the URMP violin parts.
With STRAdi input, OPHMM maintains relatively high TR but shows MeanAE of roughly 2 beats and SD above 12 beats on both datasets.
Thus, some performances satisfy the window-based tracking criterion while still containing severe position errors.
Spurious notes and missed onsets may distort the HMM observation likelihood and trigger incorrect state transitions.
OLTWArzt is more robust to such transcription noise and achieves better robustness and precision with STRAdi input, making it the better-matched tracker for the proposed pipeline.}

\begin{figure}[t]
    \centering
    \begin{subfigure}{\linewidth}
      \centering
      \includegraphics[width=\linewidth]{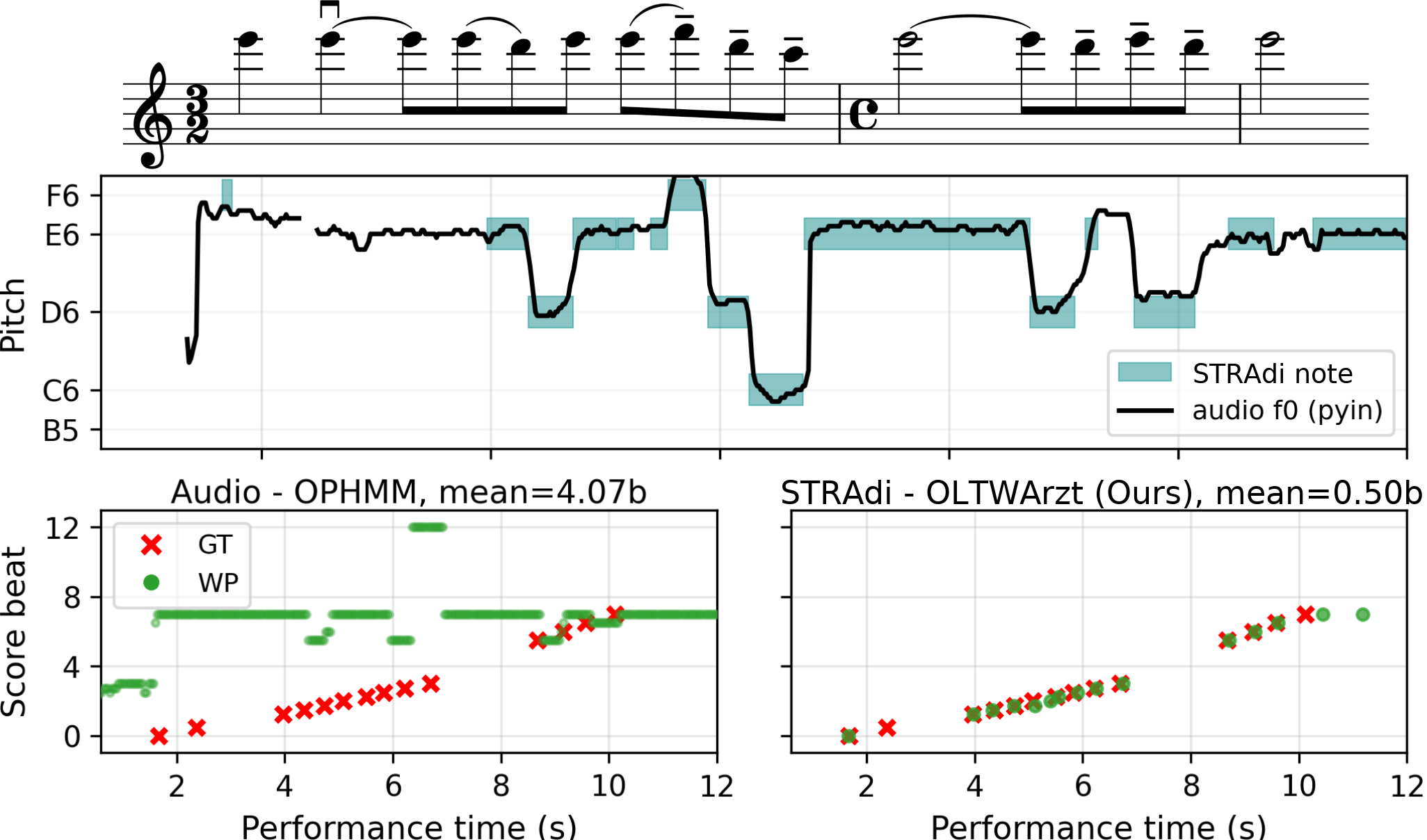}
      \caption{Vibrato and re-onsets --- Kreisler, \textit{Preghiera}}
      \label{fig:vibrato-example}
    \end{subfigure}
    
    \vspace{0.5em}
    
    \begin{subfigure}{\linewidth}
      \centering
      \includegraphics[width=\linewidth]{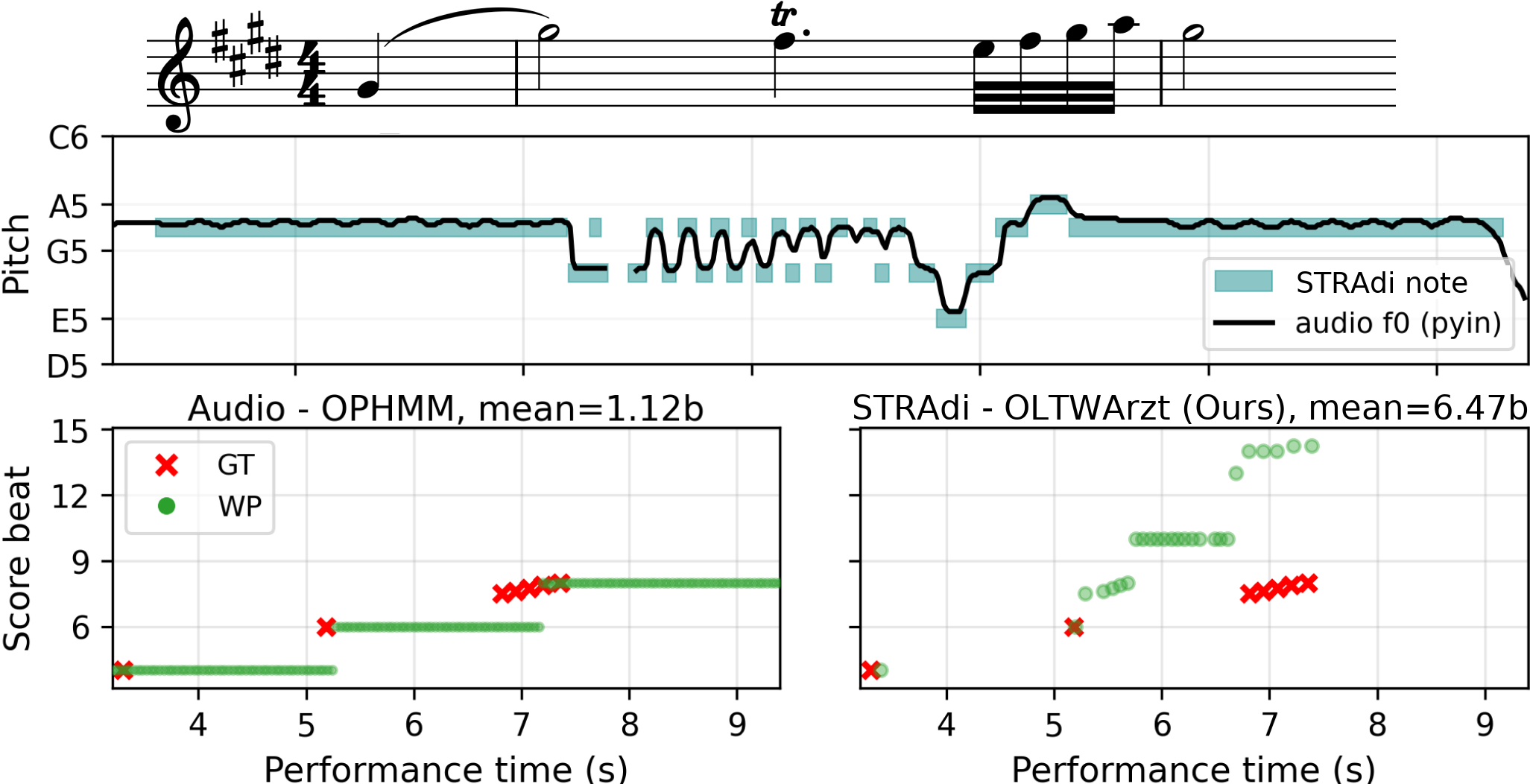}
      \caption{Trill ornament --- Chopin, \textit{Nocturne No.~20 in C\# minor}}
      \label{fig:trill-example}
    \end{subfigure}
    \caption{Score following examples: transcribe-and-track advantage (a) and limitation (b).
  Top: STRAdi outputs and audio F0; bottom: warping paths and ground truth ($\times$).}
    \label{fig:examples}
    \vspace{-10pt}
\end{figure}

\subsubsection{Advantages and limitations of transcribe-and-track}

Figure~\ref{fig:examples} presents pipeline-level examples comparing Audio+OPHMM and STRAdi+OLTWArzt, illustrating how transcribe-and-track introduces an intermediate symbolic representation between the continuous violin signal and the discrete score.
This score-compatible abstraction can suppress performance-level acoustic variation while preserving note-level events useful for alignment.

In Figure~\ref{fig:vibrato-example}, sustained vibrato and repeated re-onsets make frame-level audio features ambiguous: the audio F0 oscillates within a narrow range, and similar pitch content recurs later in the score.
\blue{The Audio+OPHMM pipeline locks onto a later occurrence of the same pattern, whereas STRAdi+OLTWArzt follows the cleaner note-level representation and achieves a MeanAE of 0.5\,b.}
Figure~\ref{fig:trill-example} shows the opposite case. 
Although a trill is written compactly with a \textit{tr.} marking, the performance contains rapid pitch alternations.
STRAdi transcribes these alternations as discrete note events, producing a stream that is more detailed than the score and misleading the symbolic tracker (MeanAE $= 6.47$\,b), while audio tracking remains more accurate (MeanAE $= 1.12$\,b).

Together, these examples show that the transcribe-and-track pipeline benefits from
score-compatible abstraction rather than maximally detailed transcription.
It works well when AMT attenuates continuous violin-specific variation but
can fail when ornaments introduce discrete events that are not explicitly
represented in the score.
This limitation is consistent with prior observations in symbolic alignment,
where score--performance mismatches are addressed using more flexible
representations~\cite{peter2023online,peter2024gluenote}.
Incorporating MusicXML-level markings, such as ornaments and articulations,
into the tracking pipeline may help bridge this gap, and remains for future work.

\subsection{Real-Time Considerations}

\begin{table}[t!]
    \centering
    \small
    \setlength{\tabcolsep}{3pt}
    \begin{tabular}{@{}lccc@{}}
    \toprule
    \textbf{Hardware} & \textbf{STRAdi}
    & \textbf{+OLTWArzt} & \textbf{+OPHMM} \\
    \midrule
    GPU (RTX 2080 Ti) & 0.0323 & 0.0334 & 0.0336 \\
    CPU (Apple M5)    & 0.3009 & 0.3090 & 0.3098 \\
    \bottomrule
    \end{tabular}
    \caption{Streaming real-time factor (RTF) measured on URMP and
    KRAISLER ($n{=}94$).}
    \label{tab:rtf}
    \vspace{-13pt}
\end{table}

Table~\ref{tab:rtf} reports the file-level mean RTF of
STRAdi and the complete transcribe-and-track pipelines with
OLTWArzt and OPHMM, using a 200\,ms input chunk.
Runtime is dominated by the STRAdi frontend, while both
score-following algorithms introduce only modest additional
computational overhead.
All configurations achieve an RTF well below 1 on both GPU
and CPU, supporting interactive real-time operation.
STRAdi has a model-intrinsic delay of 128\,ms from the causal
STFT window, excluding input chunking.

\section{Conclusion and Future Work}\label{sec:conclusion}

\blue{We presented STRAdi, a fully causal violin transcription model,}
and used it to enable real-time transcribe-and-track score following
for violin. Despite strict causality, the model remains close to its
offline non-causal counterpart and competitive with prior offline
violin transcription models, showing that accurate real-time violin
AMT is feasible.
When paired with a symbolic tracker, the proposed pipeline
\blue{improves tracking robustness over audio-based input}, especially
in violin-silent passages where audio trackers tend to drift.
Our analysis further shows that AMT benefits score following by
providing a score-compatible symbolic abstraction, rather than a
maximally detailed account of the audio.
These results suggest that real-time transcribe-and-track can extend
beyond piano to acoustically challenging melodic instruments such
as violin.

\blue{The same approach could also support real-time transcription
of other melodic instruments that share weak onsets and continuous
pitch variation. A broader analysis across varied performances and
live score-following settings could further clarify how ornaments,
transcription errors, and score--performance mismatches affect
practical use. Such analysis may guide tighter integration between
transcription and tracking and improve system reliability.}

\section{AI Usage Statement}
Large language models were used to assist with coding, data visualization,
and manuscript writing, including grammar correction and sentence-level editing.

\section{Acknowledgements}
This work was supported by the National Research Foundation of Korea (NRF) grant funded by the Korea government (MSIT) under Grant RS-2023-NR077289.

\bibliography{ISMIRtemplate}

\begin{thebibliography}{10}
\providecommand{\url}[1]{#1}
\csname url@samestyle\endcsname
\providecommand{\newblock}{\relax}
\providecommand{\bibinfo}[2]{#2}
\providecommand{\BIBentrySTDinterwordspacing}{\spaceskip=0pt\relax}
\providecommand{\BIBentryALTinterwordstretchfactor}{4}
\providecommand{\BIBentryALTinterwordspacing}{\spaceskip=\fontdimen2\font plus
\BIBentryALTinterwordstretchfactor\fontdimen3\font minus \fontdimen4\font\relax}
\providecommand{\BIBforeignlanguage}[2]{{%
\expandafter\ifx\csname l@#1\endcsname\relax
\typeout{** WARNING: IEEEtran.bst: No hyphenation pattern has been}%
\typeout{** loaded for the language `#1'. Using the pattern for}%
\typeout{** the default language instead.}%
\else
\language=\csname l@#1\endcsname
\fi
#2}}
\providecommand{\BIBdecl}{\relax}
\BIBdecl

\bibitem{makemusic_smartmusic}
``{MakeMusic},'' \url{https://www.makemusic.com}, 2026, accessed: 24/04/2026.

\bibitem{metronaut}
{Antescofo}, ``{Metronaut},'' \url{https://metronautapp.com}, 2026, accessed: 24/04/2026.

\bibitem{mypianist}
{Colla Parte Oy}, ``{MyPianist: AI Accompanist},'' \url{https://mypianist.app}, 2026, accessed: 24/04/2026.

\bibitem{hawthorne2018onsets}
C.~Hawthorne, E.~Elsen, J.~Song, A.~Roberts, I.~Simon, C.~Raffel, J.~Engel, S.~Oore, and D.~Eck, ``Onsets and frames: Dual-objective piano transcription,'' in \emph{Proc. of the 19th Int. Society for Music Information Retrieval Conf.}, Paris, France, 2018, pp. 50--57.

\bibitem{hawthorne2021sequence}
C.~Hawthorne, I.~Simon, R.~Swavely, E.~Manilow, and J.~Engel, ``Sequence-to-sequence piano transcription with transformers,'' in \emph{Proc. of the 22nd Int. Society for Music Information Retrieval Conf.}, Online, 2021, pp. 246--253.

\bibitem{Kong:21}
Q.~Kong, B.~Li, X.~Song, Y.~Wan, and Y.~Wang, ``High-resolution piano transcription with pedals by regressing onset and offset times,'' \emph{IEEE/ACM Transactions on Audio, Speech, and Language Processing}, vol.~29, pp. 3707--3717, 2021.

\bibitem{toyama2023hft}
K.~Toyama, T.~Akama, Y.~Ikemiya, Y.~Takida, W.-H. Liao, and Y.~Mitsufuji, ``Automatic piano transcription with hierarchical frequency-time transformer,'' in \emph{Proc. of the 24th Int. Society for Music Information Retrieval Conf.}, Milan, Italy, 2023, pp. 215--222.

\bibitem{park_matchmaker_2025}
J.~Park, C.~Cancino-Chac\'{o}n, S.~Chiruthapudi, and J.~Nam, ``Matchmaker: An open-source library for real-time piano score following and systematic evaluation,'' in \emph{Proc. of the 26th Int. Society for Music Information Retrieval Conf.}, Daejeon, South Korea, 2025, pp. 91--99.

\bibitem{kwon2024towards}
T.~Kwon, D.~Jeong, and J.~Nam, ``Towards efficient and real-time piano transcription using neural autoregressive models,'' \emph{IEEE/ACM Transactions on Audio, Speech, and Language Processing}, vol.~32, pp. 5106--5116, 2024.

\bibitem{kusaka2024mobileamt}
Y.~Kusaka and A.~Maezawa, ``Mobile-amt: Real-time polyphonic piano transcription for in-the-wild recordings,'' in \emph{Proc. of the 32nd European Signal Processing Conf. (EUSIPCO)}, Lyon, France, 2024, pp. 36--40.

\bibitem{hu2025minimum}
P.~Hu, S.~Peter, J.~Schl{\"u}ter, and G.~Widmer, ``Exploring system adaptations for minimum latency real-time piano transcription,'' in \emph{Proc. of the 26th Int. Society for Music Information Retrieval Conf.}, Daejeon, South Korea, 2025, pp. 83--90.

\bibitem{Tamer2023}
N.~C. Tamer, Y.~Ozer, M.~M\"{u}ller, and X.~Serra, ``High-resolution violin transcription using weak labels,'' in \emph{Proc. of the 24th Int. Society for Music Information Retrieval Conf.}, Milan, Italy, 2023, pp. 223--230.

\bibitem{wang2026vioptt}
T.-K. Wang, Y.-P. Peng, L.~Su, and V.~K.~M. Cheung, ``{VioPTT}: Violin technique-aware transcription from synthetic data augmentation,'' in \emph{Proc. of the IEEE Int. Conf. on Acoustics, Speech and Signal Processing (ICASSP)}, 2026, pp. 15\,947--15\,951.

\bibitem{Dixon:05}
S.~Dixon, ``An on-line time warping algorithm for tracking musical performances,'' in \emph{Proc. of the 19th Int. Joint Conf. on Artificial Intelligence (IJCAI)}, Edinburgh, Scotland, 2005.

\bibitem{arzt_towards_2010}
A.~Arzt and G.~Widmer, ``\BIBforeignlanguage{en}{Towards {Effective} {Any}-{Time} {Music} {Tracking}},'' in \emph{\BIBforeignlanguage{en}{Proceedings of the {Starting} {AI} {Researchers} {Symposium} ({STAIRS}), held at {ECAI} 2010}}, Lisbon, Portugal, 2010.

\bibitem{nakamura2016real}
T.~Nakamura, E.~Nakamura, and S.~Sagayama, ``Real-time audio-to-score alignment of music performances containing errors and arbitrary repeats and skips,'' \emph{IEEE/ACM Transactions on Audio, Speech, and Language Processing}, vol.~24, no.~2, pp. 329--339, 2016.

\bibitem{peter2025pairing}
S.~Peter, P.~Hu, and G.~Widmer, ``Pairing real-time piano transcription with symbol-level tracking for precise and robust score following,'' in \emph{Proc. of the Sound and Music Computing Conf. (SMC)}, 2025.

\bibitem{sigtia2016end}
S.~Sigtia, E.~Benetos, and S.~Dixon, ``An end-to-end neural network for polyphonic piano music transcription,'' \emph{IEEE/ACM Transactions on Audio, Speech, and Language Processing}, vol.~24, no.~5, pp. 927--939, 2016.

\bibitem{kelz2016potential}
R.~Kelz, M.~Dorfer, F.~Korzeniowski, S.~B{\"o}ck, A.~Arzt, and G.~Widmer, ``On the potential of simple framewise approaches to piano transcription,'' in \emph{Proc. of the 17th Int. Society for Music Information Retrieval Conf.}, New York City, USA, 2016, pp. 475--481.

\bibitem{mt3}
J.~Gardner, I.~Simon, E.~Manilow, C.~Hawthorne, and J.~Engel, ``{MT3}: Multi-task multitrack music transcription,'' in \emph{Proc. of the Int. Conf. on Learning Representations (ICLR)}, 2022.

\bibitem{kim2025d3rm}
H.~Kim, T.~Kwon, and J.~Nam, ``D3rm: A discrete denoising diffusion refinement model for piano transcription,'' in \emph{Proc. of the IEEE Int. Conf. on Acoustics, Speech and Signal Processing (ICASSP)}, 2025, pp. 1--5.

\bibitem{basicpitch}
R.~M. Bittner, J.~J. Bosch, D.~Rubinstein, G.~Meseguer-Brocal, and S.~Ewert, ``A lightweight instrument-agnostic model for polyphonic note transcription and multipitch estimation,'' in \emph{Proc. of the IEEE Int. Conf. on Acoustics, Speech and Signal Processing (ICASSP)}, Singapore, 2022, pp. 781--785.

\bibitem{cheuk2021reconvat}
K.~W. Cheuk, D.~Herremans, and L.~Su, ``{ReconVAT}: A semi-supervised automatic music transcription framework for low-resource real-world data,'' in \emph{Proc. of the 29th ACM International Conference on Multimedia}, 2021.

\bibitem{maman2022unaligned}
B.~Maman and A.~H. Bermano, ``Unaligned supervision for automatic music transcription in the wild,'' in \emph{Proc. of the 39th International Conference on Machine Learning}, 2022.

\bibitem{Dannenberg:84}
R.~B. Dannenberg, ``An on-line algorithm for real-time accompaniment,'' in \emph{Proc. of the International Computer Music Conference (ICMC)}, Paris, France, 1984.

\bibitem{vercoe1984synthetic}
B.~Vercoe, ``The synthetic performer in the context of live performance,'' in \emph{Proc. of the International Computer Music Conference (ICMC)}, 1984, pp. 199--200.

\bibitem{cano1999score}
P.~Cano, A.~Loscos, and J.~Bonada, ``Score-performance matching using {HMM}s,'' in \emph{Proc. of the International Computer Music Conference (ICMC)}, Beijing, China, 1999.

\bibitem{raphael2001music}
C.~Raphael, ``A bayesian network for real-time musical accompaniment,'' in \emph{Advances in Neural Information Processing Systems}, 2001.

\bibitem{nakamura2015autoregressive}
E.~Nakamura, P.~Cuvillier, A.~Cont, N.~Ono, and S.~Sagayama, ``Autoregressive hidden semi-markov model of symbolic music performance for score following,'' in \emph{Proc. of the 16th Int. Society for Music Information Retrieval Conf.}, Malaga, Spain, 2015, pp. 392--398.

\bibitem{nakamura2015outer}
E.~Nakamura, T.~Nakamura, Y.~Saito, N.~Ono, and S.~Sagayama, ``Outer-product hidden {M}arkov model and polyphonic {MIDI} score following,'' \emph{Journal of New Music Research}, vol.~43, no.~2, pp. 183--201, 2014.

\bibitem{Arzt:15}
A.~Arzt and G.~Widmer, ``Real-time music tracking using multiple performances as a reference,'' in \emph{Proc. of the 16th Int. Society for Music Information Retrieval Conf.}, Malaga, Spain, 2015, pp. 357--363.

\bibitem{brazier2021line}
C.~Brazier and G.~Widmer, ``On-line audio-to-lyrics alignment based on a reference performance,'' in \emph{Proc. of the 22nd Int. Society for Music Information Retrieval Conf.}, Online, 2021, pp. 66--73.

\bibitem{park2024real}
J.~Park, S.~Yong, T.~Kwon, and J.~Nam, ``A real-time lyrics alignment system using chroma and phonetic features for classical vocal performance,'' in \emph{Proc. of the IEEE Int. Conf. on Acoustics, Speech and Signal Processing (ICASSP)}, 2024, pp. 1371--1375.

\bibitem{cancinochacon2023accompanion}
C.~Cancino-Chac\'{o}n, S.~Peter, P.~Hu, E.~Karystinaios, F.~Henkel, F.~Foscarin, and G.~Widmer, ``The {ACCompanion}: Combining reactivity, robustness, and musical expressivity in an automatic piano accompanist,'' in \emph{Proc. of the 32nd International Joint Conference on Artificial Intelligence (IJCAI)}, Macao, SAR, China, 2023, pp. 5779--5787.

\bibitem{peter2023online}
S.~Peter, ``Online symbolic music alignment with offline reinforcement learning,'' in \emph{Proc. of the 24th Int. Society for Music Information Retrieval Conf.}, Milan, Italy, 2023, pp. 634--641.

\bibitem{peter2024gluenote}
S.~Peter and G.~Widmer, ``{TheGlueNote}: Learned representations for robust and flexible note alignment,'' in \emph{Proc. of the 25th Int. Society for Music Information Retrieval Conf.}, San Francisco, CA, USA, 2024, pp. 603--610.

\bibitem{group-normalization}
Y.~Wu and K.~He, ``Group normalization,'' in \emph{Proc. European Conf. Computer Vision (ECCV)}, 2018, pp. 3--19.

\bibitem{Huang:24}
Y.-F. Huang, N.~Moran, S.~Coleman, J.~Kelly, S.-H. Wei, P.-Y. Chen, Y.-H. Huang, T.-P. Chen, Y.-C. Kuo, and Y.-C. Wei, ``{MOSA}: Music motion with semantic annotation dataset for cross-modal music processing,'' \emph{IEEE/ACM Transactions on Audio, Speech, and Language Processing}, vol.~32, pp. 4157--4170, 2024.

\bibitem{li2018creating}
B.~Li, X.~Liu, K.~Dinesh, Z.~Duan, and G.~Sharma, ``Creating a multi-track classical music performance dataset for multimodal music analysis: Challenges, insights, and applications,'' \emph{IEEE Transactions on Multimedia}, vol.~21, no.~2, pp. 522--535, 2016.

\bibitem{duan2010multiple}
Z.~Duan, B.~Pardo, and C.~Zhang, ``Multiple fundamental frequency estimation by modeling spectral peaks and non-peak regions,'' \emph{IEEE Transactions on Audio, Speech, and Language Processing}, vol.~18, no.~8, pp. 2121--2133, 2010.

\bibitem{kraisler}
H.~Kim, J.~Park, S.~Lee, T.~Kwon, S.~Won, and J.~Nam, ``{KRAISLER}: A multi-track dataset of piano and violin duet recordings for music information retrieval research,'' \emph{Transactions of the International Society for Music Information Retrieval}, vol.~9, no.~1, pp. 456--473, 2026.

\bibitem{crepe}
J.~W. Kim, J.~Salamon, P.~Li, and J.~P. Bello, ``{CREPE}: A convolutional representation for pitch estimation,'' in \emph{Proc. of the IEEE Int. Conf. on Acoustics, Speech and Signal Processing (ICASSP)}, Calgary, Canada, 2018, pp. 161--165.

\bibitem{raffel2014mir_eval}
C.~Raffel, B.~McFee, E.~J. Humphrey, J.~Salamon, O.~Nieto, D.~Liang, and D.~P.~W. Ellis, ``mir\_eval: A transparent implementation of common {MIR} metrics,'' in \emph{Proc. of the 15th Int. Society for Music Information Retrieval Conf.}, Taipei, Taiwan, 2014, pp. 367--372.

\bibitem{cont2007mirex}
A.~Cont, D.~Schwarz, N.~Schnell, and C.~Raphael, ``Evaluation of real-time audio-to-score alignment,'' in \emph{Music Information Retrieval Evaluation eXchange (MIREX)}, Vienna, Austria, 2007.

\bibitem{duan2011state}
Z.~Duan and B.~Pardo, ``A state space model for online polyphonic audio-score alignment,'' in \emph{Proc. of the IEEE Int. Conf. on Acoustics, Speech and Signal Processing (ICASSP)}, 2011, pp. 197--200.

\end{thebibliography}

\end{document}